\documentclass[11pt,a4paper]{article}
\usepackage[T1]{fontenc}
\usepackage[utf8]{inputenc}
\usepackage{lmodern}
\usepackage{textcomp}
\usepackage[margin=1in]{geometry}
\usepackage{booktabs}
\usepackage{amsmath}
\usepackage{graphicx}
\usepackage{xcolor}
\usepackage{microtype}
\usepackage{caption}
\usepackage[hidelinks]{hyperref}

\newcommand{\dn}{Dunnock}
\newcommand{\mm}{\,mm}
\newcommand{\um}{\,\textmu m}
\newcommand{\pc}{\,\%}
\newcommand{\m}{$-$}
\newcommand{\code}[1]{\texttt{#1}}

\title{Dunnock, an open-source nesting engine for sheet metal}
\author{Erik Fornlund\\Polhem Labs AB\\\texttt{eriknollett@gmail.com}}
\date{December 2026}

\begin{document}
\maketitle

\begin{abstract}
Nesting places flat parts on sheets of material so that little is wasted. We present Dunnock, an open-source nesting program for sheet metal. It is about 6,000 lines of C++ code, with one dependency, and was made for planners who need an answer in seconds. Irregular parts with holes are packed on any number of sheets of fixed size, and the smaller parts are placed in the holes of the larger parts. The core of this program is a separation search that moves parts between sheets. This search stops after a fixed amount of work and does not take the clock into account, so the same input always gives the same output. The search idea came from a strip packer called Sparrow, and the code was written independently. The collision test is exact. Each no-fit region is bracketed by two polygons, and only the positions between them require an exact test. Dunnock was compared with six open-source programs on the 23 instances of the Sparrow paper, on 2500 by 1250\mm{} sheets, with five seeds, a single core and time limits of 10, 60 and 600 seconds. All layouts were checked by the same program. On 19, 18 and 20 of the 23 instances, Dunnock used less material than the best run of every other program. On another 12 instances kept apart, it did so on 12, 12 and 8. At 10 seconds, compared to the best other program, the median saving in sheet length was 3.7\pc{} for jobs with more than one sheet, and 0.3\pc{} for jobs with a single sheet. In an ablation analysis, the squeeze was shown to carry the result. The code, benchmark and all results are publicly available.
\end{abstract}

\section{Introduction}

A laser, plasma or waterjet machine cuts flat parts from metal sheets. Nesting determines where each part is placed on the sheets. With a tighter layout fewer sheets are used, and the piece left over at the end is longer and can be sent back into stock.

In a workshop's planning software, nesting is a step that a person performs many times a day. This gives three constraints. First, the planner is waiting. The first layout should come immediately, and the final layout should come about ten seconds later. Second, the answer must repeat. The same layout should come up for the same job every time. Without it, a layout cannot be checked, discussed or sent to the floor with confidence. Third, real parts have holes, and real jobs have many sheets. A small part may lie in the cutout of a larger part, and the material comes in sheets of fixed size.

The most powerful nesting programs published answer another question. They ask how tight a strip can be when the search runs for many minutes. Sparrow~\cite{gardeyn2025sparrow} is the best of them today. It packs an endless strip of parts without holes, and its paper reports 20-minute runs on three threads. This work is excellent, and we have taken a few things from it below, but it does not answer the planner's question.

We tried the open-source programs first. They are listed in Table~\ref{tab:programs}. Sparrow packs a strip and does not accept holes. ironnest and libnest2d pack sheets but do not accept holes in parts. PackingSolver, Deepnest and SVGnest pack sheets and holes, but in our runs they searched until a clock stopped them, so the layout depends on machine speed. None of them fulfilled all three constraints, so we built our own program.

The program is named Dunnock after a small bird. Its Swedish name, \emph{järnsparv}, means iron sparrow. The name refers to two of the programs it is compared with, Sparrow and ironnest.

The Sparrow authors write that research on nesting has stalled because of ``a high barrier to entry and a widespread lack of reproducibility'', and they published their source code to change this~\cite{gardeyn2025sparrow}. We agree and follow their example. Our code is open source, and every number in this paper can be recalculated from published rows. They also write that most of Sparrow's components ``can thus easily be incorporated into solution strategies for other 2D nesting problems such as bin packing''. The Sparrow author has since built a version for bin packing, but its source is closed~\cite{sparrow61}. Our version is open, and we are not aware of another open version.

This paper makes four contributions. One is a separation search on fixed sheets. Sparrow's idea is transferred from a single strip to a plan of sheets. A part can move to another sheet, an emptied sheet is removed, and a part in a hole moves with the part around it (Section~\ref{sec:squeeze}). Another is bracketed no-fit polygons. Each fast collision answer is exactly the same as the answer of the exact test (Section~\ref{sec:bracket}), since two polygons with known error bracket each no-fit region from inside and outside. The program also gives equal bytes for equal inputs. The search counts its work, the geometry uses integers, and the program's arithmetic only uses operations that each platform rounds in the same way. We report what this took, including a difference of one ulp in \code{pow} that changed layouts between two operating systems (Section~\ref{sec:determinism}). The last is a benchmark with one checker. It has seven programs, 35 public instances, three time limits and five seeds. Each row is published and the stages of the program are tested by ablation (Sections~\ref{sec:benchmark} and~\ref{sec:results}).

When set to work for about ten seconds on one core, in 19 of 23 public instances, Dunnock used less material than the best run of every other program. When the work was set to 60 and 600 seconds, it did so in 18 and 20. In the 12 other instances, kept apart from the tuning, it did so in 12, 12, and 8. This advantage is greatest in jobs that require more than one sheet. There, the median saving compared to the best other program at ten seconds was 3.7\pc{} of sheet length. It is 0.3\pc{} in single sheet jobs.

\section{The problem}

Input is a job with a list of part types. Each type has an outline, any number of holes and a quantity. If the planner knows the date the part's production starts, that is also given. Sheets come in one or more formats. Each format is a rectangle of length and width, and the number in stock is given if known. The settings are the spacing between parts, the distance to the edge of the sheet, and the turns a part can take. These can be quarter turns, half turns or none at all. When there are half turns or none, the direction of the drawing is retained. This is important for grain and brushed surfaces.

A layout is considered legal when each part is inside its sheet by the edge distance and every two parts have at least the spacing between them. A part may be inside the hole of another part, with the same spacing to the edge of the hole.

The goal has three levels. The first is to leave as few parts unplaced as possible. Second, use as little material as possible. Third, the length used on the final sheet should be as short as possible. The used length of a sheet is the distance from its left edge to the right end of its parts. The rest of the last sheet is the remnant. In our benchmark all sheets have the same format, so the target is a single number, which we call sheet lengths. It is the number of full sheets plus the used length of the last sheet, as a share of the sheet length.

Some things are not covered. With one exception (Section~\ref{sec:geometry}), Dunnock does not turn parts by free angles. It does not allow two parts to share the same cut.

One call gives up to three plans. The first is packed for the least amount of material. The second keeps the parts that start early on the first sheets. The third stays inside the stock when the first does not. The benchmark scores the first plan.

\section{Related work}

The no-fit polygon of two parts is the set of relative positions where they overlap. With that, the collision test becomes the test of a point in a polygon. Bennell and Oliveira~\cite{bennell2008} give the standard account.

Some strip packers allow parts to overlap and then remove the overlap by local search. Egeblad, Nielsen and Odgaard~\cite{egeblad2007} and Umetani et al.~\cite{umetani2009} move one part at a time to a position with less overlap. When they cannot fix a layout, they leave it by the weights of guided local search~\cite{voudouris1999}. These weights increase on the pairs that keep colliding. Sparrow~\cite{gardeyn2025sparrow} is the best program of its kind today, and it is open source. Its collision engine, jagua-rs~\cite{gardeyn2026jagua}, uses a complete test as well as a cheap surrogate test.

This problem with fixed sheets is known as irregular bin packing. Martinez-Sykora et al.~\cite{martinezsykora2017} and Abeysooriya, Bennell and Martinez-Sykora~\cite{abeysooriya2018} solve it with free rotation. The second paper compares placement rules for bins. One of them is the minimum-length rule, which our first layout uses. PackingSolver~\cite{packingsolver} packs irregular parts into bins by tree search. Fontan and Libralesso~\cite{fontan2020} used this approach for guillotine problems.

Mathematical solvers already stop the search on a count of the work, so that a run can be repeated. Gurobi has a work limit~\cite{gurobi}, CPLEX has a deterministic time limit~\cite{cplex}, and CP-SAT has a deterministic time~\cite{cpsat}. Sparrow's Python bindings received an evaluation budget in 2026~\cite{spyrrow}. Their documentation says that a run on any machine will give the same result, up to floating-point differences between processor architectures. Counting work is not our idea. Section~\ref{sec:determinism} explains how we carry it to equal bytes.

SVGnest~\cite{svgnest} and Deepnest~\cite{deepnest} place parts by no-fit polygons and search the order and turns with a genetic algorithm. libnest2d~\cite{libnest2d} arranges parts in two slicers widely used for 3D printing. ironnest~\cite{ironnest} builds a sheet nester on jagua-rs.

\section{Method}
\label{sec:method}

\begin{figure}[t]
\centering
\includegraphics[width=\textwidth]{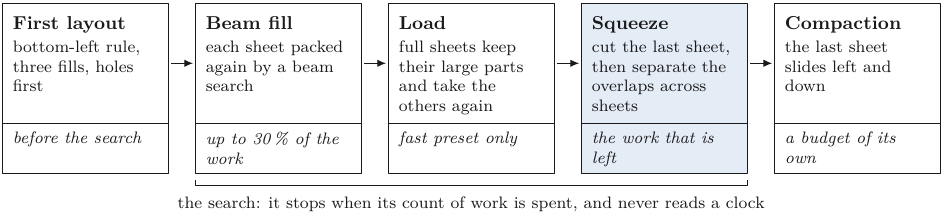}
\caption{The stages of one call. The lower part of each box says when a stage runs or how much work it may
spend. The load runs in the fast preset on jobs of more than one sheet. A stage's plan replaces the plan before
it only when it is better. The shaded stage is the main search.}
\label{fig:pipeline}
\end{figure}

A single call takes the parts, sheet formats and settings and returns the plan. The plan shows where each part is and by which turn for each sheet. The stages are shown in Figure~\ref{fig:pipeline}. The first layout is a greedy fill and comes at once. With the search turned off, calls returned it in a median of 0.04 seconds over the 35 benchmark instances and a maximum of 3.9 seconds, on a laptop. Then the search spends a fixed count of work on three ideas. The first is the beam fill, which repacks each sheet. The second is the load, which repacks the full sheets around their large parts. The third is the squeeze, which shortens the last sheet. It overlaps the parts and then separates them. A stage's plan replaces the previous plan only when it is better, so the result is never worse than the first layout.

This program contains about 6,000 lines of C++17. It has one dependency, Clipper2~\cite{clipper2}, for clipping and offsetting polygons. It has a C interface of four functions, plus a Python package.

\subsection{Geometry}
\label{sec:geometry}

Each coordinate is an integer in micrometres. The outline of a part is grown by half the spacing with round joins. When the grown outlines of two parts share area, they collide. A round join is a polygon at most 2\um{} inside the true arc, so two placed parts are at least the spacing less 4\um{} apart. There is no floating-point tolerance to tune.

The solid of a placed part is its grown outline without its holes, and each hole is shrunk by half the spacing. If the grown outline of another part is inside a shrunk hole, the two parts do not collide, and the spacing to the edge of the hole is maintained. Parts are ordered by their outline area, so a ring is placed before the parts that fit into it.

A part takes the turns that the job allows. If a turn gives the same shape as an earlier turn, for example a rectangle at 180 degrees, it is tried only once.

A part drawn at an odd angle wastes its bounding box. When quarter turns are allowed, each part type is first rotated so that its smallest bounding rectangle is parallel to the axes. This happens only if the rectangle is at least 1\pc{} smaller than the drawn bounding box. The angle comes from an edge of the convex hull. It is calculated only with addition, subtraction, multiplication, division and square root. The rotated outline is grown and its holes are shrunk by a bound that covers the rounding. For parts under 30 m this bound is 2\um{}. If the reader rotates the drawn part by the reported angle in floating point, the part will be inside the packed part and the spacing for it will hold. Straightening is turned off in the benchmark because its instances fix the turns.

\subsection{Bracketed no-fit polygons}
\label{sec:bracket}

Exact no-fit polygons of detailed outlines are expensive. A 300\mm{} circle drawn with a chord tolerance of 0.01\mm{} has 273 vertices. The cost of the Minkowski sum of two outlines increases with the product of their sizes. A nesting program can simplify the outlines and accept a small error, or leave them as they are and pay. Dunnock simplifies them and keeps the error on both sides.

Each outline is simplified by the Ramer--Douglas--Peucker method~\cite{ramer1972,douglas1973}. It starts with a tolerance of 0.5\mm{} and gives a maximum of 40 vertices and 8 convex pieces. The limits are 80 and 16 for jobs with a maximum of 48 part types. The program keeps a bound $e$ on the distance between the simplified outline and the true outline. For jobs with up to 400 parts, it takes the finest outlines whose sums fit a fixed allowance of work. For each pair of part types and for each difference in their turns, it constructs a Minkowski sum $S$ of the fixed outline and the reflected moving outline. This sum is constructed from their convex pieces by ear clipping and then by Hertel--Mehlhorn merging~\cite{hertel1983}. Every other turn of the pair is the same sum, rotated and moved exactly.

Let $s$ be the spacing, and $e_A$ and $e_B$ the bounds of the two outlines. When the position of $B$ is closer than $s$ to the sum of the true outlines, the grown outlines of $A$ and $B$ share area, up to the few micrometres of the round joins. Hence two offsets of $S$ bracket the region. The first is called the core. It is made with round joins and is inside the region:

\[\text{core} = S \text{ grown by } s - e_A - e_B - 10\text{\,\textmu m}\]

The second is called the outer polygon. It is made with square joins and contains the region:

\[\text{outer} = S \text{ grown by } s + e_A + e_B + 8\text{\,\textmu m}\]

\begin{figure}[t]
\centering
\includegraphics[width=\textwidth]{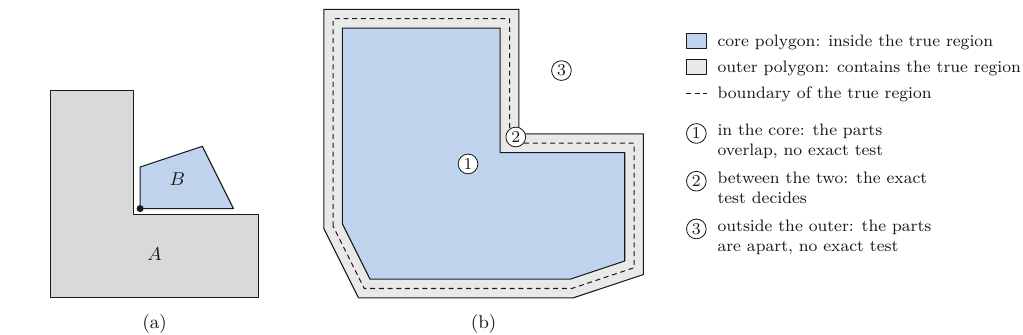}
\caption{The collision test for one pair of parts. (a) An L-shaped part $A$ and a four-sided part $B$, each
grown by half the spacing; the dot is $B$'s reference point. (b) The positions of that point at which the two
parts overlap, and the two polygons that bracket them. The band between the core and the outer polygon is
$2(e_A + e_B) + 18$\um{} wide; it is drawn wider than it is.}
\label{fig:bracket}
\end{figure}

A position within the core collides. A position outside the outer polygon does not. The exact intersection of the grown outlines runs just between those two (Figure~\ref{fig:bracket}). Hence every answer is the answer of the exact test. This simplification takes time in a thin band but does not cause any loss in correctness. A build with one compiler flag checks each quick answer against the exact test.

A third offset of $S$ is just outside the outer polygon and gives the candidate positions. At the vertices of this offset, $B$ touches $A$. A map of free cells, 2.5\mm{} wide, shows where on the sheet a part with many candidates can be free at all. This map rejects only what the exact test rejects.

\subsection{First layout}

Each sheet is filled by the bottom-left rule. A part goes to the lowest free candidate position, and to the leftmost of these. Candidates are the corners to the right of and above placed parts, positions inside the holes of placed parts, and the vertices of no-fit polygons.

Each trial sheet is filled three times. The box fill uses only bounding-box candidates. The shape fill places each part in the lowest, leftmost free spot over all its turns. The length fill takes the turn where the position leaves the shortest used length. This is the minimum-length rule compared for bins by Abeysooriya et al.~\cite{abeysooriya2018}. The fill that holds more large parts is kept. It is measured by the sum of area to the power 1.5. In the shape and length fills, a part first tries the holes of the placed parts that can hold it. When there are multiple sheet formats, each new sheet takes the format and fill with the largest part area per sheet cost.

The memory and work of this stage are limited by counts, never by the clock. No-fit polygons are kept up to 192 MB. The least recently used ones are removed and rebuilt when needed. It gives the same data, and therefore the same answers. After 30,000 sums, multiplied by the scale of the preset, subsequent sheets take only the box fill. Each limit keeps the layout legal and only makes it looser.

\subsection{Beam fill}

The plan is then packed again with one extra fill per sheet. It is a beam search over partial sheets, modelled on the tree search of PackingSolver~\cite{packingsolver,fontan2020}. This code is our own. A node is a partial sheet. Its children place a part of one of the first three part types in order, at each free candidate in each allowed turn. Every child is accepted by the exact test. With a choice between three types, the search can find interlocking pairs. Each level keeps its best nodes. They are ranked by part area per used length, and then by the waste behind a skyline. The beam starts at 1 and doubles up to 64 as long as the sheet's share of the work lasts. Up to 30\pc{} of the search work can be spent on the beam fill. After that, the plan is packed once more with the turns tried in the drawing's order, and the better plan is kept.

\subsection{Squeeze across sheets}
\label{sec:squeeze}

The squeeze is the main search of the program. Its idea comes from Sparrow~\cite{gardeyn2025sparrow}. The layout is made slightly shorter, parts are allowed to overlap each other, and that overlap is removed by guided local search. Sparrow shortens a single strip. The layout of a workshop is a row of full sheets and a partially used last sheet, and the material to be saved is on that last sheet. Therefore our squeeze reduces the used length of the last sheet and moves parts between sheets. This code is our own. It uses integers, a seeded generator and counted work, and the only judge is the exact test.

The moving parts belong to the last sheet, and to as many sheets before it as together have a maximum of 400 parts of a maximum of 200 part types. A part in the hole of another part moves along with that part.

An attempt consists of four steps. In the first step the used length of the last sheet is reduced by 4\pc{}. Parts that cross the new end are moved inside it, or moved to another sheet when they do not fit. In the second step, each part that overlaps with another is moved, in shuffled order, to the pose with the least weighted overlap among the poses sampled on the moving sheets. Of these poses, 50 are drawn uniformly, 25 are close to the part, and 16 touch another part at a vertex of their no-fit polygon. Then a coordinate descent starts from the best pose. In the third step the weights are changed. After each round, the weight of each pair that still overlaps increases, and the other weights decrease towards 1. Pairs that keep colliding become heavier, and this moves the search away from a layout that it cannot fix. The fourth step is the judgement. An attempt is counted only when no pair overlaps, and each moved sheet is then rebuilt, part by part, through the exact test. If the test rejects a placement, the attempt is dropped and the last accepted layout is kept.

The overlap of two parts is the depth of the position of the moving part inside the outer no-fit polygon of that pair. Outside the polygon it is 0. The outer polygon contains every colliding position, so a position with an overlap of 0 is one that the quick test calls clear. As in Sparrow's measure, the depth is scaled by the hull areas of the two parts. Therefore, the cost of a shallow overlap of two large parts is the same as the cost of a deep overlap of two small parts.

\begin{figure}[t]
\centering
\includegraphics[width=\textwidth]{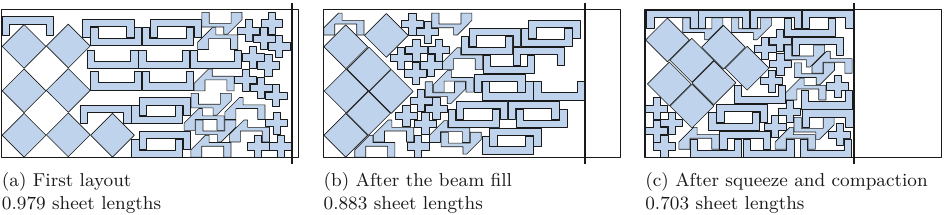}
\caption{The public instance shapes1 after each stage (fast preset, seed 0): (a) the first layout as a call
with the search off returns it, (b) the layout of a build that stops before the squeeze, and (c) the release's.
The heavy line marks the used length.}
\label{fig:stages}
\end{figure}

A failed attempt halves the cut, down to 0.2\pc{} of the used length. At the smallest cut, a failed attempt first exchanges two parts of different types. Every fourth failure is a kick. In the kick the last sheet gets 8\pc{} more length and three pairs switch positions. When all parts of a sheet have moved to other sheets, that sheet is removed, and this saves one complete sheet. The squeeze returns its best accepted layout. It is the one with the fewest sheets, and then the shortest last sheet. Figure~\ref{fig:stages} shows one instance after each stage.

The presets add phases to this base search, modelled on Sparrow's exploration and compression phases. When there is no more progress in the base search, an exploration begins. The last sheet is cut in 0.1\pc{} steps. A layout that comes apart is accepted and cut again. One that does not goes into a pool, and subsequent attempts start from this pool, with two large parts swapped. The thorough preset keeps a fifth of the squeeze work for a compression with very small cuts. When 30\pc{} of its work passes without a shorter layout, it starts a one-sheet search again on another random stream.

\subsection{Load and compaction}

The fast preset includes an extra step for jobs with more than one sheet. Before the squeeze, each sheet except the last keeps its large parts. These are parts whose area is at least 30\pc{} of the area of its largest part. After that, starting with the largest, the sheet is offered every other part again. The loaded plan must use the same number of sheets as the plan it replaces. Then the two plans are squeezed for a short while, and the better one goes ahead. This step is skipped when the last sheet ends in its first quarter, as the squeeze will empty such a sheet by itself.

After the search, the parts of the last sheet slide left and down as far as the exact test accepts.

\subsection{Presets}

There are three presets for the search (Table~\ref{tab:presets}). Each has the settings of the best experiment build at its time limit in our benchmark runs on the public instances. The seconds are the time that the work limits take on the largest public instances, on one core of the benchmark's cloud machine. Small jobs are completed much sooner.

\begin{table}[!htb]
\centering
\small
\begin{tabular}{lrrr}
\toprule
 & fast & balanced & thorough \\
\midrule
Work limit, millions of counted units & 255 & 1,960 & 21,460 \\
No-fit sums built at most & 30,000 & 210,000 & 1,740,000 \\
Tuned for, seconds & 10 & 60 & 600 \\
\midrule
Exploration, share of the squeeze's work & 80\pc & 80\pc & 100\pc \\
Smallest cut of the used length & 0.2\pc & 0.1\pc & 0.1\pc \\
Overlap scale: (hull area $a$ $\times$ hull area $b$) to the power & 2/8 & 3/8 & 3/8 \\
Load of the full sheets before the squeeze & yes & no & no \\
Extra phase after the base search & yes & no & no \\
The squeeze goes on while it gains & no & yes & yes \\
Compression after the squeeze & no & no & 20\pc \\
Restart of a stalled one-sheet search & no & no & after 30\pc \\
\bottomrule
\end{tabular}
\caption{The presets. The repository lists every setting.}
\label{tab:presets}
\end{table}

\section{Determinism}
\label{sec:determinism}

In each run of the same build, the same input, preset and seed yield the same output bytes. Four choices make this possible.

Collision tests, no-fit sums, free-cell maps, overlap measures and search state copies each add a constant amount to a counter. The search runs as long as the counter is below the preset limit and never reads the clock. A faster machine will finish sooner with the same bytes.

The program runs on the calling thread and does not retain any thread-local data. Its random numbers come from a seeded 64-bit integer mixer. The seed in the input shifts the stream, and seed 0 is the stream that ships.

The program's code uses integers and the five IEEE operations that every platform rounds correctly. They are addition, subtraction, multiplication, division and square root. It does not call any other function of the maths library, because other functions may differ in the last bit between libraries. We learned this the hard way. An early 2.0.0 build scaled the overlap by $x^{0.375}$ with the \code{pow} function. Between the C libraries of Linux (glibc) and Windows (MinGW), \code{pow} showed a one-unit difference in the last place in 5,498 of the 3,998,577 values sampled. This was enough for the balanced preset to give different layouts on Windows than on Linux. Now the scale is three square roots, cubed. This change, compared to the build before it, changed the bytes of 129 out of 175 balanced runs and 148 out of 175 thorough runs. There was no change in sheet count, and the mean length changed by +0.028\pc{} and \m{}0.036\pc{}.

Clipper2 calls \code{sin}, \code{cos}, \code{atan2} and \code{acos} for its round joins. We sampled them as Clipper2 calls them. Out of 1,000,000 values, the two libraries showed a one-unit difference in the last place on 251, 233, 237 and 0. Clipper2 rounds offset outlines to whole micrometres, and so far this rounding has absorbed the difference in every output we have compared. This is the only place where the guarantee rests on a measurement rather than a rule.

This build uses \code{-O2 -ffp-contract=off -fno-fast-math} and no \code{-march}. Hence the compiler does not fuse any multiply-add and does not select any instructions by the machine.

We compared the outputs of Linux x86-64 (GCC) and Windows x86-64 (MinGW GCC) builds byte by byte. For this paper we also built the program for macOS on arm64 with Apple clang and compared it with the Linux results. All 13 golden checks of the repository yielded the recorded bytes. We also repeated 175 fast, 175 balanced and 35 thorough runs of the benchmark, and all 385 runs yielded the published sheet lengths down to the last digit. The repository's continuous integration runs the golden checks on every platform it builds a package for, and it fails on a platform where the bytes are different. We claim equal bytes for each build, and we have found no two builds of the release that differ.

The seconds of a run depend on the machine. The work limits are set for the cloud machine of the benchmark. On a faster machine the run ends sooner and does not search further. Section~\ref{sec:times} gives the seconds, and Section~\ref{sec:limits} tells what it does to the comparison.

\section{Benchmark method}
\label{sec:benchmark}

The 23 public instances are taken from the Sparrow paper~\cite{gardeyn2025sparrow}. Thirteen of them are classic strip-packing instances collected by ESICUP~\cite{esicup}, the EURO working group on cutting and packing. They are albano, blaz1, dagli, fu, jakobs1, jakobs2, mao, marques, shapes0, shapes1, shirts, swim and trousers. The instance blaz1 is called SHAPES2 in that paper, a name from Oliveira, Gomes and Ferreira~\cite{oliveira2000}. The remaining ten, gardeyn0 to gardeyn9, were introduced by that paper. Four of them are from garment cutting, five have metalworking and shipbuilding shapes, and one is from direct-to-film printing. We read these 23 instances from Sparrow's repository at version 0.3.0, and the Gardeyn instances in their variant with quarter turns. They consist of 12 to 161 parts of 4 to 112 types. In no instance is there a part with a hole.

In the held-out set, there are the 12 ESICUP strip-packing instances that are not among the 23 instances. They are dighe1, dighe2, han, and poly1a to poly5b. These test whether the program fits only the 23 instances it was developed on. We set these aside partway through development and tuned on the 23 instances. They are not an untouched test set. After putting them aside, we also measured candidate builds against them, and at least one choice used that result. The fast preset kept its overlap scale because the other candidate did worse on these 12 instances.

The rules are the same for each program. Each instance is scaled so that its strip is 1230\mm{} high. This fits between the edge distances of a 2500 by 1250\mm{} sheet. The supply of sheets is unlimited. The spacing between the parts and the distance to the edge of the sheet are both 5\mm{}. Each instance has its own set of allowed turns. A layout only counts when one shared checker accepts it. Each part must be placed, each part must be inside the sheet by the edge distance, and every two parts must be at least the spacing apart, with a tolerance of 0.01\mm{}. No program is given a score based on its own report.

The measure is sheet lengths. For a sheet nesting program this is the full sheets plus the used length of the last sheet. For the strip packer this is the strip length. Both are given in units of the 2500\mm{} of the sheet. Less is better.

\begin{table}[t]
\centering
\small
\resizebox{\textwidth}{!}{%
\begin{tabular}{llll}
\toprule
Program & Version & Licence & What it packs, and how it ran \\
\midrule
\dn{} & 2.0.0 & Apache-2.0 & Sheets; parts in holes; stops on counted work \\
PackingSolver \cite{packingsolver} & 0.1.1402 & MIT & Sheets; parts in holes; no seed, one run per limit \\
ironnest \cite{ironnest} & 0.6.2 & MPL-2.0 & Sheets; no holes in parts; an effort setting, no time limit \\
Deepnest \cite{deepnest} & 1.6.0-beta.1 & MIT & Sheets; parts in holes; run as the application \\
SVGnest \cite{svgnest} & commit 1248dc2 & MIT & Sheets; parts in holes; run in a headless browser \\
libnest2d \cite{libnest2d} & commit 663daa6 & LGPL-3.0 & Sheets; convex hulls; no time limit, no seed \\
Sparrow \cite{gardeyn2025sparrow} & 0.3.0 & MIT & One strip; no holes in parts; one worker thread \\
\bottomrule
\end{tabular}}
\caption{The programs compared, each at a fixed version.}
\label{tab:programs}
\end{table}

Table~\ref{tab:programs} lists five sheet nesting programs and one strip packer. The programs that take a time limit were run at 10, 60 and 600 seconds, with five seeds where they take a seed. ironnest takes an effort setting rather than a time limit. We gave it three settings, one for each limit, and let each run complete, although some took more than 20 minutes. libnest2d takes neither a limit nor a seed, so the best of four of its settings counts at each limit. Both choices favour the other program. Deepnest and SVGnest will keep searching until they are stopped. A run gives its best layout at the limit, or its first layout when that comes later. A run that takes more than 1.1 times the limit is dropped. A program that does not return a legal layout for an instance at a limit does not count there. Out of a total of 35 instances, PackingSolver has a counted layout at each limit on 33 or 34, ironnest on 29 or 30, Deepnest on 26 to 34, and SVGnest on 14 to 26.

Dunnock ran all three of its presets with seeds 0 to 4. Each run had its own cloud container with one physical x86-64 core and 16 GB of memory. No program was built for the machine's own instruction set. The rows of the other programs, with seeds 1 to 5, in the same container size, were taken from an earlier run of the same harness. The total benchmark is about 250 core-hours.

Sparrow is only a reference, not an equal opponent. It packs an endless strip and cannot cut it into sheets, so it solves another problem. A strip does not lose any material at the end of a sheet. Where Dunnock's layout is one sheet, a strip and a sheet are the same, and there we also compare with the length of Sparrow. Where there are more sheets in the layout, Sparrow is not taken into account. Section~\ref{sec:sparrow} provides a comparison without this rule.

A robust win means that, in at least 3 out of 5 seeds, Dunnock's sheet lengths are strictly shorter than every other program's best run at the same time limit. A tie is not a win. The gap is the length of Dunnock divided by the length of the best other program, minus 1. It is the mean over the seeds, then the median over the instances. With a negative gap, Dunnock uses less material.

\section{Results}
\label{sec:results}

\subsection{Wins and gaps}

\begin{table}[t]
\centering
\small
\setlength{\tabcolsep}{5pt}
\begin{tabular}{llcccc}
\toprule
Preset (limit) & Set & Wins per seed & Robust wins & On every seed & Gap, median (mean) \\
\midrule
fast (10\,s) & public & 20/18/17/18/19 & 19 of 23 & 15 & \m0.88\pc{} (\m1.93\pc) \\
balanced (60\,s) & public & 16/20/17/18/17 & 18 of 23 & 13 & \m0.79\pc{} (\m1.35\pc) \\
thorough (600\,s) & public & 19/20/18/20/17 & 20 of 23 & 11 & \m0.58\pc{} (\m1.96\pc) \\
\midrule
fast (10\,s) & held-out & 11/9/12/12/10 & 12 of 12 & 8 & \m1.45\pc{} (\m1.55\pc) \\
balanced (60\,s) & held-out & 11/11/11/11/12 & 12 of 12 & 9 & \m1.22\pc{} (\m1.25\pc) \\
thorough (600\,s) & held-out & 9/7/11/9/8 & 8 of 12 & 6 & \m0.39\pc{} (\m0.48\pc) \\
\bottomrule
\end{tabular}
\caption{\dn{} 2.0.0 against the best run of the six other programs. No run had a fault, an error or a missing
row.}
\label{tab:summary}
\end{table}

\begin{figure}[t]
\centering
\includegraphics[width=\textwidth]{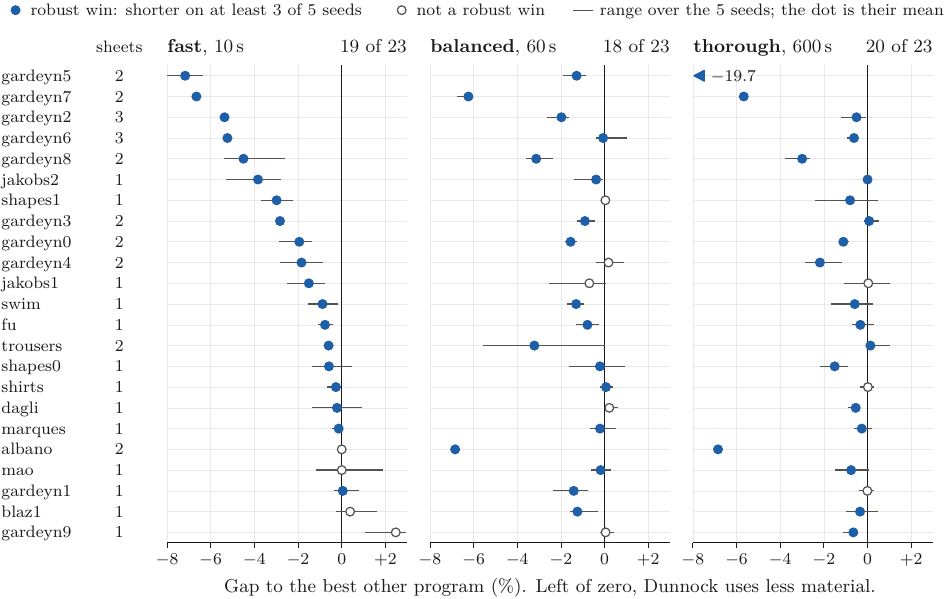}
\caption{Gap to the best other program on each public instance at the three limits: the mean over five seeds,
with their range. The instances are in the order of their gap at ten seconds, and \emph{sheets} is the number
of sheets in \dn's layout. The scale is cut at \m8\pc; the arrowhead marks gardeyn5 at 600 seconds, which lies
beyond it.}
\label{fig:public}
\end{figure}

Out of 23 public instances at the three limits, Dunnock was shorter than all other programs in 19, 18 and 20 instances (Table~\ref{tab:summary}, Figure~\ref{fig:public}). Of these wins, 15, 13 and 11 hold on all five seeds.

As time passes, the shape of the lead changes. At ten seconds, 8 instances are won by 2\pc{} or more. At 60 and 600 seconds this drops to 4 and 5, and 10 and 9 instances are within half a percent of the best other program. With more time, the others catch up on the smaller jobs. At 600 seconds gardeyn5 has a gap of \m{}19.7\pc{} against Deepnest, because at that limit PackingSolver and ironnest returned no layout for that instance.

\subsection{Against each program}

\begin{table}[t]
\centering
\small
\setlength{\tabcolsep}{4pt}
\resizebox{\textwidth}{!}{%
\begin{tabular}{llcccccc}
\toprule
Preset & Set & PackingSolver & Sparrow (one sheet) & ironnest & Deepnest & SVGnest & libnest2d \\
\midrule
fast & public & 20/22, \m2.51 & 11/13, \m0.74 & 17/18, \m15.90 & 14/14, \m10.97 & 8/8, \m14.99 & 23/23, \m16.77 \\
balanced & public & 20/22, \m1.26 & 9/13, \m0.46 & 17/17, \m11.97 & 16/16, \m8.91 & 12/12, \m11.49 & 23/23, \m17.52 \\
thorough & public & 21/21, \m0.80 & 10/13, \m0.54 & 18/18, \m12.55 & 22/22, \m9.42 & 14/14, \m11.25 & 23/23, \m18.03 \\
\midrule
fast & held-out & 12/12, \m2.49 & 12/12, \m1.69 & 12/12, \m23.60 & 12/12, \m12.98 & 6/6, \m19.60 & 12/12, \m20.55 \\
balanced & held-out & 12/12, \m1.41 & 12/12, \m1.85 & 12/12, \m19.87 & 12/12, \m12.45 & 12/12, \m15.67 & 12/12, \m22.39 \\
thorough & held-out & 9/12, \m0.66 & 11/12, \m1.64 & 12/12, \m19.92 & 12/12, \m11.83 & 12/12, \m13.52 & 12/12, \m24.16 \\
\bottomrule
\end{tabular}}
\caption{Against each program alone: robust wins over the instances for which that program has a layout, and
the median gap in percent.}
\label{tab:rivals}
\end{table}

PackingSolver is the only sheet nesting program that comes close. At ten seconds, Dunnock is shorter in 20 of 22 public instances, by a median of 2.5\pc{}, and at 600 seconds this gap narrows to 0.8\pc{} (Table~\ref{tab:rivals}). Sparrow, the strip reference, is close on one-sheet jobs. Compared to each of the other four programs, Dunnock uses a median of 9 to 24\pc{} less material at each limit.

\subsection{One sheet and more sheets}

This advantage comes from sheets. Among the 13 public instances that fit on one sheet, the median gap at the three limits was \m{}0.27, \m{}0.21 and \m{}0.34\pc{}, respectively. In the 10 instances requiring two or three sheets it was \m{}3.66, \m{}1.77 and \m{}1.64\pc{} respectively. This program is built for this case. A strip packer does not have sheet ends to plan around, and the other sheet nesting programs do not search across sheets.

\subsection{Sparrow}
\label{sec:sparrow}

Three counts show where Sparrow stands, each at 10, 60 and 600 seconds on the public instances. The first count was made without Sparrow. Compared to just the five sheet nesting programs, Dunnock has 20, 21 and 23 robust wins out of 23, so Sparrow only raises the bar. The second count is made on one sheet, where the problems are the same. There Dunnock is robustly shorter than Sparrow's best run on 11, 9 and 10 out of 13. The third count is run for run. It compares the median of Dunnock's five runs to the median of Sparrow's five runs across all 23 instances, regardless of the number of sheets. Dunnock is shorter on 18, 19 and 19. On just the ten Gardeyn instances it is shorter on 7, 8 and 8, although eight of those ten require more than one sheet, and there the uncut strip has an advantage.

Sparrow ran here with one worker thread for a maximum of ten minutes, with the sheets and spacing we chose. Its paper uses three threads for twenty minutes and no spacing. Nothing in this section can be compared to the figures in that paper.

\subsection{Seeds and the held-out set}

\begin{figure}[t]
\centering
\includegraphics[width=\textwidth]{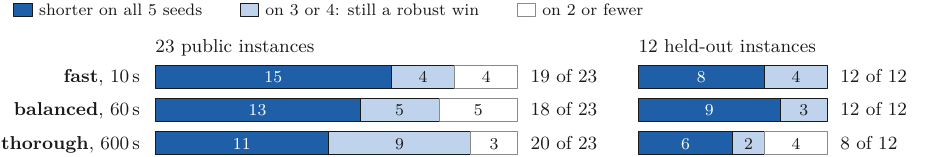}
\caption{Instances won on all five seeds, on three or four, and on two or fewer. The first two groups together
are the robust wins.}
\label{fig:seeds}
\end{figure}

\begin{figure}[t]
\centering
\includegraphics[width=\textwidth]{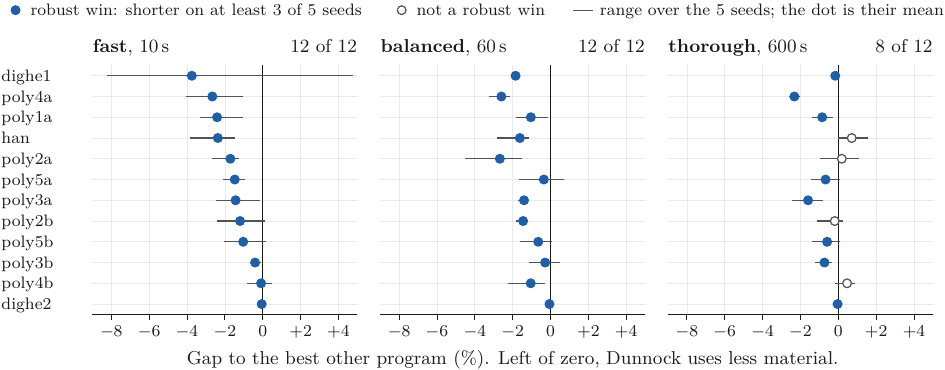}
\caption{Gap to the best other program on the 12 held-out instances, as in Figure~\ref{fig:public}.}
\label{fig:heldout}
\end{figure}

The search draws random numbers, so a win can be due to luck. Figure~\ref{fig:seeds} shows that most of them are not due to luck. At ten seconds, 15 of the 19 public wins hold on all five seeds. On the held-out set, Dunnock won all 12 instances at ten and at 60 seconds, by a median of 1.45 and 1.22\pc{} (Figure~\ref{fig:heldout}). All 12 are single-sheet jobs, and the gaps are larger there than in the public single-sheet instances. The program works at least as well on instances it was not tuned on. Dunnock won 8 out of 12 at 600 seconds. The remaining four go to Sparrow or PackingSolver, or are won on too few seeds (Section~\ref{sec:loses}).

\subsection{What each stage adds}
\label{sec:ablation}

\begin{figure}[t]
\centering
\includegraphics[width=\textwidth]{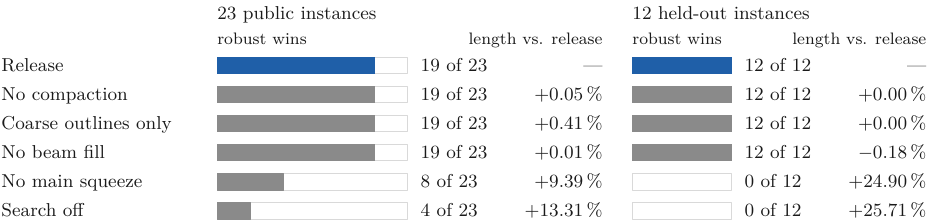}
\caption{The release build, four builds with one stage taken out, and the release build with its search off,
at the fast preset: robust wins against the other programs, and the mean sheet length against the release
build.}
\label{fig:ablation}
\end{figure}

\begin{table}[t]
\centering
\small
\resizebox{\textwidth}{!}{\begin{tabular}{lcrrcrrrc}
\toprule
 & \multicolumn{4}{c}{23 public instances} & \multicolumn{4}{c}{12 held-out instances} \\
\cmidrule(lr){2-5}\cmidrule(lr){6-9}
 & Robust & \multicolumn{2}{c}{Length against release} & Longer / & Robust & \multicolumn{2}{c}{Length against release} & Longer / \\
Build & wins & median & mean & shorter & wins & median & mean & shorter \\
\midrule
Release & 19 &  &  &  & 12 &  &  &  \\
No beam fill & 19 & +0.00\,\% & +0.01\,\% & 7 / 7 & 12 & $-$0.31\,\% & $-$0.18\,\% & 2 / 9 \\
No main squeeze & 8 & +8.40\,\% & +9.39\,\% & 21 / 0 & 0 & +18.99\,\% & +24.90\,\% & 12 / 0 \\
No compaction & 19 & +0.00\,\% & +0.05\,\% & 20 / 0 & 12 & +0.00\,\% & +0.00\,\% & 11 / 0 \\
Coarse outlines only & 19 & +0.00\,\% & +0.41\,\% & 8 / 2 & 12 & +0.00\,\% & +0.00\,\% & 0 / 0 \\
Search off & 4 & +12.09\,\% & +13.31\,\% & 23 / 0 & 0 & +20.92\,\% & +25.71\,\% & 12 / 0 \\
\bottomrule
\end{tabular}
}
\caption{The ablation in numbers. Length against the release is per instance, the mean over the seeds; the
last column of each set counts the instances that got longer and shorter.}
\label{tab:ablation}
\end{table}

To see what each stage adds, we built the program four more times. In each build, one stage is removed by a documented compile-time setting. All 35 instances were run on the fast preset with the same five seeds. We also ran the release build once for each instance, with its search switched off. This resulted in 910 runs, and no fault. The program stops at the counted work, so a build without the beam fill, the compaction or the finer outlines does not stop before that. It will spend that work in the remaining stages. Figure~\ref{fig:ablation} and Table~\ref{tab:ablation} provide the result.

The squeeze carries the result. A build that stops before the main squeeze wins 8 of the 23 public instances, not 19, and none of the 12 held-out instances. Its layouts are 8.4 and 19.0\pc{} longer in the median. The first layout alone wins 4 out of 23, with layouts 12.1\pc{} longer in the median. It is a floor, and a low one at that.

The beam fill adds nothing that we can measure at ten seconds. The program has won the same 19 and 12 instances without it. In the public set, seven instances became longer and seven instances became shorter. Nine out of twelve of the held-out set became shorter, by a median of 0.3\pc{}. There the work is better used in the squeeze.

The compaction is a small and constant gain. Without it, 20 of the 23 public instances became longer, with an average of 0.05\pc{} and a maximum of 0.7\pc{}. The finer outlines matter only in certain instances. With the coarse outlines alone, 8 public instances became longer, by up to 4.5\pc{}, and the mean increased by 0.4\pc{}. In the held-out set there is no change.

Even the build without the main squeeze runs the two short squeezes of the load on jobs with more than one sheet. A call with the search off uses the coarse outlines, so its layout is not always the first layout of a full run. Since the presets ship exactly as benchmarked, the beam fill remains in the release. The ablation suggests re-examining its share of the work.

\subsection{What the layouts look like}

\begin{figure}[tbp]
\centering
\includegraphics[width=\textwidth]{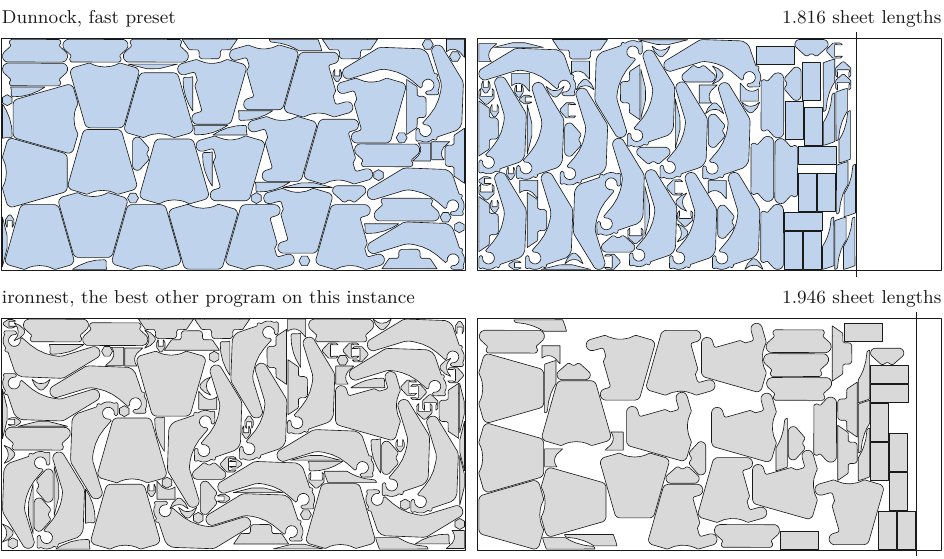}
\caption{gardeyn7 at ten seconds. \dn{} fills the first sheet and leaves about a fifth of the second as one
remnant. ironnest's layout is its best of five runs in the benchmark. In this and the next two figures the
heavy line marks the used length of the last sheet.}
\label{fig:gardeyn7}
\end{figure}

\begin{figure}[tbp]
\centering
\includegraphics[width=\textwidth]{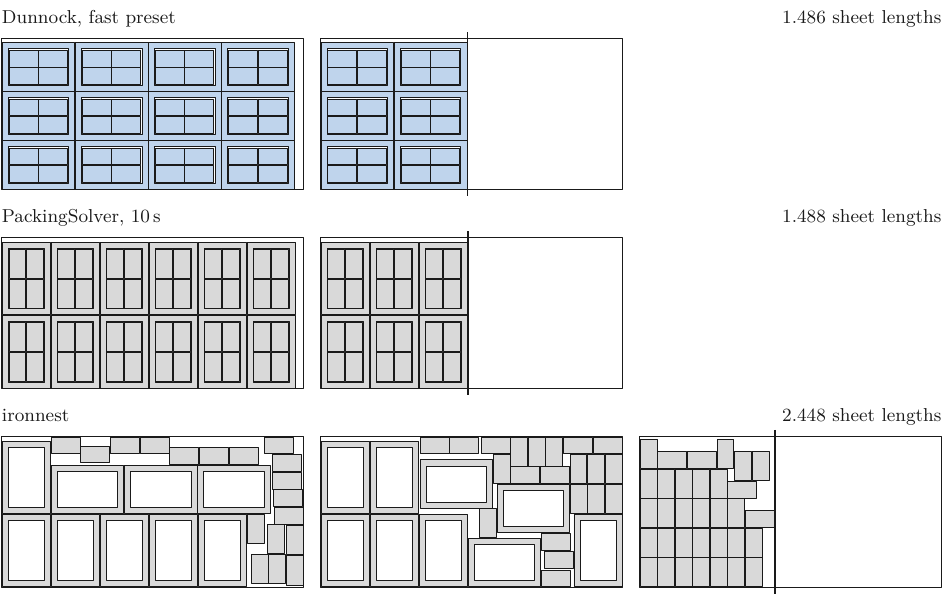}
\caption{A case of our own, since no public instance has holes: 18 frames of 600 $\times$ 400\mm{} and 72
plates that fit their cut-outs four at a time. PackingSolver and ironnest ran on a laptop under the benchmark's
rules.}
\label{fig:frames}
\end{figure}

\begin{figure}[tbp]
\centering
\includegraphics[width=\textwidth]{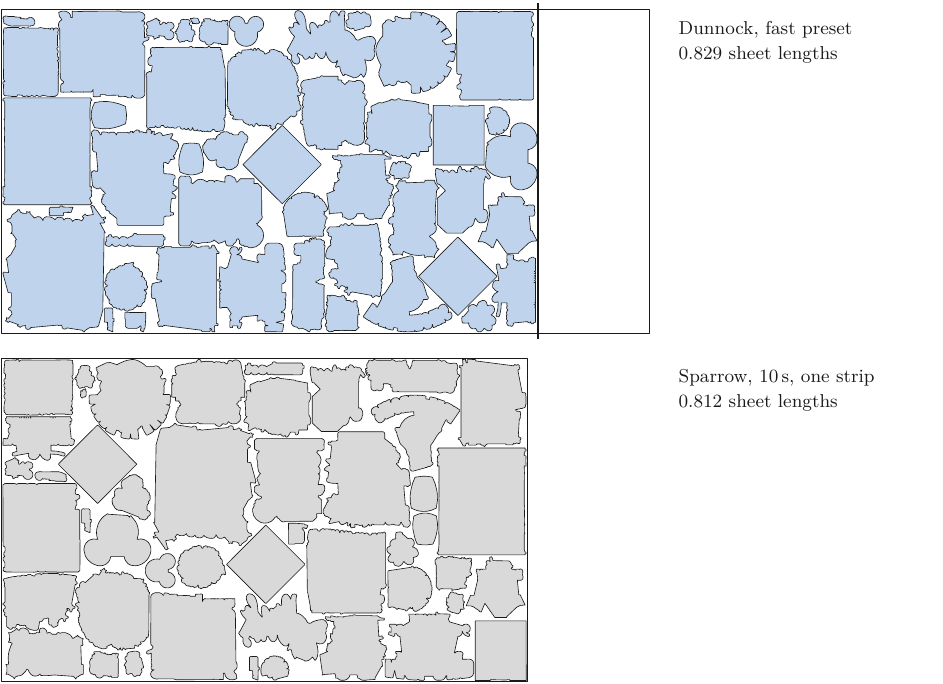}
\caption{gardeyn9 at ten seconds, the public instance \dn{} loses by most. Sparrow's layout is from a laptop run
under the benchmark's rules; its length lies inside the range of its five benchmark runs (0.806 to 0.821).}
\label{fig:gardeyn9}
\end{figure}

For this paper, the Dunnock layouts in Figures~\ref{fig:gardeyn7} and~\ref{fig:gardeyn9} were recalculated on a laptop. Their sheet lengths are equal to those of the benchmark rows. In gardeyn7, with 160 parts of 16 types, Dunnock ends up 6.7\pc{} shorter than the best other program there, ironnest (Figure~\ref{fig:gardeyn7}). In the case of the frames, both Dunnock and PackingSolver place the plates inside the frames, ending up within 0.2\pc{} of each other. ironnest does not take holes in parts and requires 65\pc{} more sheet length (Figure~\ref{fig:frames}). In gardeyn9, with 47 different parts on one sheet, Sparrow is shorter on each seed (Figure~\ref{fig:gardeyn9}).

\subsection{Times}
\label{sec:times}

\begin{table}[t]
\centering
\small
\resizebox{\textwidth}{!}{%
\begin{tabular}{llccc}
\toprule
Preset & Set & Seconds, median / max / min & Normalized, median / max / min & Over the limit \\
\midrule
fast & public & 8.23 / 13.46 / 2.82 & 7.73 / 13.00 / 2.90 & 27 (18) of 115 \\
balanced & public & 49.25 / 92.17 / 38.32 & 45.09 / 82.90 / 36.51 & 15 (9) of 115 \\
thorough & public & 553.23 / 828.44 / 389.60 & 511.89 / 781.30 / 352.29 & 30 (16) of 115 \\
\midrule
fast & held-out & 10.21 / 13.46 / 5.08 & 9.61 / 13.87 / 4.74 & 32 (24) of 60 \\
balanced & held-out & 49.21 / 71.82 / 31.46 & 47.98 / 57.16 / 27.17 & 7 (0) of 60 \\
thorough & held-out & 590.01 / 777.47 / 412.16 & 527.21 / 723.55 / 354.38 & 29 (19) of 60 \\
\bottomrule
\end{tabular}}
\caption{Wall seconds of \dn's runs on one core. Normalized seconds divide by a calibration job run in the same
container before and after each run; the count in brackets is of normalized seconds.}
\label{tab:times}
\end{table}

The presets stop on work, so the seconds of a run vary by instance and machine (Table~\ref{tab:times}). A median fast run on the public instances takes 8.2 seconds. About a quarter of the runs exceed their limit, and the longest exceeds it by 54\pc{} (92 seconds on the balanced preset). The other programs stop on the clock. Sparrow and PackingSolver runs end at most 8.5 seconds after their limit. We did not trim the work limits afterwards to hide this. The limits are those of the release, and the seconds are what they cost on this machine. The maximum memory usage of a single run is 772.7 MB.

\section{Where it loses}
\label{sec:loses}

On gardeyn9 at ten seconds, Sparrow was shorter on each seed, by an average of 2.5\pc{}, and PackingSolver was shorter on four out of five seeds. There are 47 different parts on one sheet in this instance, and this is where Sparrow's search is strongest. At 60 seconds Dunnock was on par with Sparrow, behind by an average of 0.05\pc{}, and at 600 seconds it was shorter on every seed. At ten seconds on albano, Dunnock finished 1 to 26\um{} behind ironnest's best run on each seed, a 0.001\pc{} gap. These two lengths agree up to five digits, and a length that is not shorter is not a win. At ten seconds blaz1 and mao were won on one and two seeds out of five. Both are within the spread between the seeds.

On one sheet, dagli, shapes1 and gardeyn9 at 60 seconds, and jakobs1, shirts and gardeyn1 at 600 seconds averaged within 0.25\pc{} of Sparrow's best run and were won on a maximum of two seeds. At 60 seconds jakobs1 is only won on two seeds, despite being 0.7\pc{} shorter on average. The only loss other than a tie on more than one sheet was gardeyn4 at 60 seconds, where PackingSolver was shorter on three of the five seeds. In the held-out set at 600 seconds, han goes to Sparrow by 0.7\pc{}, while poly2a and poly4b go to PackingSolver by less than 0.5\pc{}. poly2b is shorter on average and is only won on two seeds. With ten minutes on a small sheet, both programs search further than Dunnock.

Dunnock loses on one sheet and a long search. Its work goes to the sheets and to the first seconds.

\section{Limits}
\label{sec:limits}

We only tested open-source programs and did not test commercial nesting software. The benchmark is ours. We chose the sheet size, spacing, time limits and win rule for the workshop's problem. Sparrow's paper measures the density of one strip without spacing when running for 20 minutes on three threads, and nothing here can be compared to its figures. Only a few instances are sheet metal. Most of the ESICUP instances come from garment cutting and puzzles. Five of the ten Gardeyn instances are metalworking and shipbuilding shapes. We use these sets because they are publicly available and anyone can run them.

There are no holes in any public instance, so the benchmark does not measure parts in holes. The tests of the program and Figure~\ref{fig:frames} cover that case. A public set of sheet-metal jobs with holes would be more valuable. Dunnock only turns parts by quarter turns, so the free-rotation variants of the Gardeyn instances are not run here.

The result depends on the machine. Dunnock stops based on work and the other programs stop based on a clock. On a faster machine they search more in their ten seconds, but Dunnock does not. The counts in this paper apply to the benchmark machine. A work limit that follows machine speed would close this gap, but the bytes would no longer be equal across machines. About a quarter of Dunnock's runs take longer than the limit against which they are compared (Table~\ref{tab:times}). The rows for the other programs, with seeds 1 to 5 instead of seeds 0 to 4 for Dunnock, were taken from an earlier run of the same harness in the same container size.

As mentioned in Section~\ref{sec:benchmark}, the held-out set guided one choice. It is a check on over-fitting, not an untouched test set. The presets were tuned on the same 23 public instances on which the main result is reported, and the held-out set is the check on this.

A robust win is a count of seeds, not an average. Five robust wins have a mean gap equal to or greater than zero, because on the seeds where they lose, they lose by more. They are gardeyn1 at ten seconds, shirts at 60, and jakobs2, gardeyn3 and trousers at 600, all within 0.14\pc{}. Three instances that are shorter on average are not considered wins. Each instance is listed in the appendix. Many wins are small. Of the 10 public one-sheet instances won at ten seconds, 6 were won by more than half a percent.

The other programs have options that we did not tune. Each ran at its documented defaults under our rules. Equal bytes have been compared on few platforms. They were compared byte for byte on two, and on the third by the golden checks and the sheet lengths of benchmark runs (Section~\ref{sec:determinism}). The ablation only covers the fast preset. What each stage adds at 60 and 600 seconds is not measured.

\section{What we took from others, and what is ours}

The squeeze follows the separation search of Sparrow (Gardeyn, Vanden Berghe and Wauters), along with its overlap measure, sampling counts and phases. The beam fill follows the tree search of PackingSolver (Fontan). Both of these programs have the MIT licence. We wrote our own code using these ideas. Clipper2 (Johnson) performs the polygon clipping. Mathematical solvers already count work instead of time.

Our part is to turn these ideas into a program that a planner can use. Part of that is an open-source squeeze for cut sheets. Sparrow packs one strip. Our squeeze works across sheets. A part beyond the cut moves to another sheet, an emptied sheet is removed, and a part in a hole moves along with the part around it. We are not aware of another open one. Another part is equal bytes for equal input. The search counts its work, the geometry uses integers, and the program's arithmetic rounds the same everywhere. A layout can be recalculated, checked and sent to the floor as the approved layout. This program is fast without any loss in exactness. Each pair of parts has two no-fit polygons with known error, one inside the true region and the other around it, and only the positions between those two receive the exact test. Sparrow's collision engine also uses a fast test with a complete test~\cite{gardeyn2026jagua}, but bracketing the no-fit polygon from both sides is our own construction. The last part is the result. Dunnock places parts in holes, uses any number of sheets, and answers in ten seconds on one core. It uses less material in 19 of 23 public instances than every other open-source program we tested.

\section{Code and data}

The program is at \url{https://github.com/Polhem-AB/dunnock} under the Apache-2.0 licence, with a Python package named \code{dunnock}. The repository contains the benchmark harness, a container image that gets each program in its fixed version, the checker, and every row behind the tables in this paper in \code{benchmarks/results/2.0.0}. A single command checks these files against their manifest and rewrites the scores. The scripts that calculate the numbers and draw the figures in this paper from the rows are in the same repository, as are the ablation rows.

\section*{Acknowledgements}

We thank Jeroen Gardeyn, Greet Vanden Berghe and Tony Wauters for Sparrow, its instances and the case they make for open research in nesting; Florian Fontan for PackingSolver; Angus Johnson for Clipper2; and ESICUP for keeping the classic instances public.

\bibliographystyle{plain}
\bibliography{refs}

\begin{thebibliography}{10}

\bibitem{abeysooriya2018}
Ranga~P. Abeysooriya, Julia~A. Bennell, and Antonio Martinez-Sykora.
\newblock Jostle heuristics for the {2D}-irregular shapes bin packing problems
  with free rotation.
\newblock {\em International Journal of Production Economics}, 195:12--26,
  2018.

\bibitem{bennell2008}
Julia~A. Bennell and Jose~F. Oliveira.
\newblock The geometry of nesting problems: a tutorial.
\newblock {\em European Journal of Operational Research}, 184(2):397--415,
  2008.

\bibitem{deepnest}
{deepnest-next contributors}.
\newblock Deepnest, version 1.6.0-beta.1.
\newblock \url{https://github.com/deepnest-next/deepnest}, 2025.

\bibitem{douglas1973}
David~H. Douglas and Thomas~K. Peucker.
\newblock Algorithms for the reduction of the number of points required to
  represent a digitized line or its caricature.
\newblock {\em The Canadian Cartographer}, 10(2):112--122, 1973.

\bibitem{spyrrow}
Paul Durand-Lupinski.
\newblock spyrrow, version 0.10.0: {P}ython bindings of {S}parrow.
\newblock \url{https://github.com/PaulDL-RS/spyrrow}, 2026.

\bibitem{egeblad2007}
Jens Egeblad, Benny~K. Nielsen, and Allan Odgaard.
\newblock Fast neighborhood search for two- and three-dimensional nesting
  problems.
\newblock {\em European Journal of Operational Research}, 183(3):1249--1266,
  2007.

\bibitem{esicup}
{ESICUP}.
\newblock Datasets of the {EURO} special interest group on cutting and packing,
  commit 154a8f0.
\newblock \url{https://github.com/ESICUP/datasets}, 2026.

\bibitem{packingsolver}
Florian Fontan.
\newblock {PackingSolver}: a solver for (geometrical) packing problems, version
  0.1.1402.
\newblock \url{https://github.com/fontanf/packingsolver}, 2026.

\bibitem{fontan2020}
Florian Fontan and Luc Libralesso.
\newblock An anytime tree search algorithm for two-dimensional two- and
  three-staged guillotine packing problems, 2020.
\newblock arXiv:2004.02603, version 2.

\bibitem{sparrow61}
Jeroen Gardeyn.
\newblock Comment on issue 61 of the {S}parrow repository.
\newblock
  \url{https://github.com/JeroenGar/sparrow/issues/61#issuecomment-3689543512},
  2025.
\newblock 24 December 2025.

\bibitem{gardeyn2025sparrow}
Jeroen Gardeyn, Greet {Vanden Berghe}, and Tony Wauters.
\newblock An open-source heuristic to reboot {2D} nesting research, 2025.
\newblock arXiv:2509.13329, version 4, 6 October 2026.

\bibitem{gardeyn2026jagua}
Jeroen Gardeyn, Greet {Vanden Berghe}, and Tony Wauters.
\newblock Decoupling geometry from optimization in {2D} irregular cutting and
  packing problems: an open-source collision detection engine.
\newblock {\em INFORMS Journal on Computing}, 38(5):1761--1775, 2026.
\newblock doi:10.1287/ijoc.2024.1025.

\bibitem{cpsat}
{Google}.
\newblock {OR-Tools} {CP-SAT} parameters: max\_deterministic\_time.
\newblock
  \url{https://github.com/google/or-tools/blob/stable/ortools/sat/sat_parameters.proto},
  2026.

\bibitem{gurobi}
{Gurobi Optimization}.
\newblock Gurobi {O}ptimizer reference manual: the {WorkLimit} parameter.
\newblock
  \url{https://docs.gurobi.com/projects/optimizer/en/current/reference/parameters.html},
  2026.

\bibitem{hertel1983}
Stefan Hertel and Kurt Mehlhorn.
\newblock Fast triangulation of simple polygons.
\newblock In {\em Foundations of Computation Theory}, volume 158 of {\em
  Lecture Notes in Computer Science}, pages 207--218. Springer, 1983.

\bibitem{cplex}
{IBM}.
\newblock {CPLEX} parameters reference: deterministic time limit.
\newblock
  \url{https://www.ibm.com/docs/en/icos/22.1.2?topic=parameters-deterministic-time-limit},
  2024.

\bibitem{clipper2}
Angus Johnson.
\newblock Clipper2, version 2.0.1: a polygon clipping and offsetting library.
\newblock \url{https://github.com/AngusJohnson/Clipper2}, 2026.
\newblock Development continues at
  \url{https://github.com/PolyClipping/Clipper2}.

\bibitem{martinezsykora2017}
A.~Martinez-Sykora, R.~Alvarez-Valdes, J.~A. Bennell, R.~Ruiz, and J.~M.
  Tamarit.
\newblock Matheuristics for the irregular bin packing problem with free
  rotations.
\newblock {\em European Journal of Operational Research}, 258(2):440--455,
  2017.

\bibitem{libnest2d}
Tamas Meszaros.
\newblock libnest2d, commit 663daa6.
\newblock \url{https://github.com/tamasmeszaros/libnest2d}, 2024.

\bibitem{oliveira2000}
Jos{\'e}~F. Oliveira, A.~Miguel Gomes, and J.~Soeiro Ferreira.
\newblock {TOPOS}: a new constructive algorithm for nesting problems.
\newblock {\em OR Spektrum}, 22(2):263--284, 2000.

\bibitem{svgnest}
Jack Qiao.
\newblock {SVGnest}, commit 1248dc2.
\newblock \url{https://github.com/Jack000/SVGnest}, 2024.

\bibitem{ramer1972}
Urs Ramer.
\newblock An iterative procedure for the polygonal approximation of plane
  curves.
\newblock {\em Computer Graphics and Image Processing}, 1(3):244--256, 1972.

\bibitem{umetani2009}
Shunji Umetani, Mutsunori Yagiura, Shinji Imahori, Takashi Imamichi, Koji
  Nonobe, and Toshihide Ibaraki.
\newblock Solving the irregular strip packing problem via guided local search
  for overlap minimization.
\newblock {\em International Transactions in Operational Research},
  16(6):661--683, 2009.

\bibitem{voudouris1999}
Christos Voudouris and Edward Tsang.
\newblock Guided local search and its application to the traveling salesman
  problem.
\newblock {\em European Journal of Operational Research}, 113(2):469--499,
  1999.

\bibitem{ironnest}
Jeff West.
\newblock ironnest, version 0.6.2.
\newblock \url{https://github.com/TexasCoding/ironnest}, 2026.

\end{thebibliography}

\appendix
\section{Results per instance}
\label{sec:perinstance}

Tables~\ref{tab:perpublic} and~\ref{tab:perheldout} give, per instance and limit, \dn's mean sheet lengths over
five seeds, the best run of any other program, and the gap. A gap in bold is a robust win. PS is PackingSolver,
Sp Sparrow, ir ironnest, De Deepnest, SV SVGnest and li libnest2d. Sparrow is listed only where \dn's layout is
one sheet.

\begin{table}[h!]
\centering
\resizebox{\textwidth}{!}{\begin{tabular}{lrrrrlrrlrrlr}
\toprule
 & & & & \multicolumn{3}{c}{fast (10\,s)} & \multicolumn{3}{c}{balanced (60\,s)} & \multicolumn{3}{c}{thorough (600\,s)} \\
\cmidrule(lr){5-7}\cmidrule(lr){8-10}\cmidrule(lr){11-13}
Instance & Types & Parts & Sheets & Length & Best other & Gap & Length & Best other & Gap & Length & Best other & Gap \\
\midrule
albano & 8 & 24 & 2 & 1.0980 & ir 1.0980 & +0.00 & 1.0980 & PS 1.1787 & \textbf{$-$6.85} & 1.0980 & PS 1.1787 & \textbf{$-$6.85} \\
blaz1 & 7 & 28 & 1 & 0.9022 & PS 0.8988 & +0.39 & 0.8857 & PS 0.8969 & \textbf{$-$1.25} & 0.8727 & PS 0.8757 & \textbf{$-$0.34} \\
dagli & 10 & 30 & 1 & 0.4998 & Sp 0.5008 & \textbf{$-$0.22} & 0.4952 & Sp 0.4941 & +0.22 & 0.4874 & Sp 0.4900 & \textbf{$-$0.54} \\
fu & 12 & 12 & 1 & 0.4210 & PS 0.4242 & \textbf{$-$0.76} & 0.4157 & PS 0.4189 & \textbf{$-$0.79} & 0.4109 & Sp 0.4122 & \textbf{$-$0.33} \\
jakobs1 & 25 & 25 & 1 & 0.1531 & Sp 0.1554 & \textbf{$-$1.50} & 0.1525 & Sp 0.1536 & $-$0.70 & 0.1469 & Sp 0.1469 & +0.04 \\
jakobs2 & 25 & 25 & 1 & 0.1834 & Sp 0.1907 & \textbf{$-$3.84} & 0.1786 & Sp 0.1793 & \textbf{$-$0.39} & 0.1767 & Sp 0.1767 & \textbf{+0.00} \\
mao & 9 & 20 & 1 & 0.3590 & Sp 0.3590 & +0.00 & 0.3505 & PS 0.3512 & \textbf{$-$0.18} & 0.3439 & Sp 0.3465 & \textbf{$-$0.75} \\
marques & 8 & 24 & 1 & 0.3833 & Sp 0.3839 & \textbf{$-$0.14} & 0.3787 & Sp 0.3795 & \textbf{$-$0.21} & 0.3763 & Sp 0.3773 & \textbf{$-$0.26} \\
shapes0 & 4 & 43 & 1 & 0.7895 & PS 0.7941 & \textbf{$-$0.58} & 0.7657 & PS 0.7673 & \textbf{$-$0.21} & 0.7528 & PS 0.7643 & \textbf{$-$1.50} \\
shapes1 & 4 & 43 & 1 & 0.7039 & Sp 0.7255 & \textbf{$-$2.98} & 0.6990 & Sp 0.6988 & +0.04 & 0.6897 & PS 0.6953 & \textbf{$-$0.80} \\
shirts & 8 & 99 & 1 & 0.8100 & Sp 0.8122 & \textbf{$-$0.27} & 0.8060 & Sp 0.8054 & \textbf{+0.07} & 0.7982 & Sp 0.7980 & +0.02 \\
swim & 10 & 48 & 1 & 0.5481 & Sp 0.5529 & \textbf{$-$0.88} & 0.5326 & Sp 0.5396 & \textbf{$-$1.30} & 0.5206 & PS 0.5237 & \textbf{$-$0.58} \\
trousers & 17 & 64 & 2 & 1.6933 & ir 1.7035 & \textbf{$-$0.60} & 1.5997 & PS 1.6528 & \textbf{$-$3.22} & 1.5466 & PS 1.5445 & \textbf{+0.13} \\
\midrule
gardeyn0 & 5 & 50 & 2 & 1.2779 & PS 1.3032 & \textbf{$-$1.94} & 1.2656 & PS 1.2856 & \textbf{$-$1.56} & 1.2553 & PS 1.2694 & \textbf{$-$1.11} \\
gardeyn1 & 10 & 50 & 1 & 0.4417 & Sp 0.4415 & \textbf{+0.05} & 0.4343 & Sp 0.4406 & \textbf{$-$1.42} & 0.4297 & Sp 0.4298 & $-$0.01 \\
gardeyn2 & 50 & 50 & 3 & 2.5592 & PS 2.7044 & \textbf{$-$5.37} & 2.4845 & PS 2.5346 & \textbf{$-$1.98} & 2.4410 & PS 2.4533 & \textbf{$-$0.50} \\
gardeyn3 & 100 & 100 & 2 & 1.6728 & PS 1.7215 & \textbf{$-$2.83} & 1.6157 & PS 1.6304 & \textbf{$-$0.90} & 1.5915 & PS 1.5902 & \textbf{+0.08} \\
gardeyn4 & 5 & 80 & 2 & 1.7971 & PS 1.8308 & \textbf{$-$1.84} & 1.7545 & PS 1.7514 & +0.18 & 1.6988 & PS 1.7366 & \textbf{$-$2.18} \\
gardeyn5 & 6 & 80 & 2 & 1.2818 & PS 1.3809 & \textbf{$-$7.17} & 1.2439 & PS 1.2600 & \textbf{$-$1.28} & 1.2157 & De 1.5142 & \textbf{$-$19.71} \\
gardeyn6 & 85 & 161 & 3 & 2.3004 & PS 2.4274 & \textbf{$-$5.24} & 2.3377 & PS 2.3393 & \textbf{$-$0.07} & 2.2618 & PS 2.2759 & \textbf{$-$0.62} \\
gardeyn7 & 16 & 160 & 2 & 1.8161 & ir 1.9455 & \textbf{$-$6.66} & 1.7872 & ir 1.9062 & \textbf{$-$6.24} & 1.7694 & ir 1.8757 & \textbf{$-$5.67} \\
gardeyn8 & 112 & 112 & 2 & 1.3501 & PS 1.4137 & \textbf{$-$4.50} & 1.3101 & PS 1.3525 & \textbf{$-$3.13} & 1.2868 & PS 1.3265 & \textbf{$-$2.99} \\
gardeyn9 & 47 & 47 & 1 & 0.8260 & Sp 0.8060 & +2.48 & 0.7921 & Sp 0.7917 & +0.05 & 0.7755 & Sp 0.7806 & \textbf{$-$0.65} \\
\bottomrule
\end{tabular}
}
\caption{The 23 public instances.}
\label{tab:perpublic}
\end{table}

\begin{table}[h!]
\centering
\resizebox{\textwidth}{!}{\begin{tabular}{lrrrrlrrlrrlr}
\toprule
 & & & & \multicolumn{3}{c}{fast (10\,s)} & \multicolumn{3}{c}{balanced (60\,s)} & \multicolumn{3}{c}{thorough (600\,s)} \\
\cmidrule(lr){5-7}\cmidrule(lr){8-10}\cmidrule(lr){11-13}
Instance & Types & Parts & Sheets & Length & Best other & Gap & Length & Best other & Gap & Length & Best other & Gap \\
\midrule
dighe1 & 16 & 16 & 1 & 0.5360 & PS 0.5569 & \textbf{$-$3.74} & 0.5111 & Sp 0.5207 & \textbf{$-$1.85} & 0.5110 & PS 0.5118 & \textbf{$-$0.16} \\
dighe2 & 10 & 10 & 1 & 0.5084 & PS 0.5087 & \textbf{$-$0.05} & 0.5083 & Sp 0.5086 & \textbf{$-$0.06} & 0.5082 & PS 0.5083 & \textbf{$-$0.04} \\
han & 20 & 23 & 1 & 0.3827 & PS 0.3920 & \textbf{$-$2.37} & 0.3728 & PS 0.3790 & \textbf{$-$1.62} & 0.3689 & Sp 0.3663 & +0.71 \\
poly1a & 15 & 15 & 1 & 0.1959 & Sp 0.2007 & \textbf{$-$2.41} & 0.1945 & Sp 0.1965 & \textbf{$-$1.04} & 0.1918 & PS 0.1935 & \textbf{$-$0.85} \\
poly2a & 15 & 30 & 1 & 0.3434 & Sp 0.3494 & \textbf{$-$1.71} & 0.3326 & PS 0.3418 & \textbf{$-$2.68} & 0.3261 & PS 0.3255 & +0.18 \\
poly2b & 30 & 30 & 1 & 0.4035 & PS 0.4084 & \textbf{$-$1.20} & 0.3932 & PS 0.3989 & \textbf{$-$1.45} & 0.3872 & PS 0.3880 & $-$0.19 \\
poly3a & 15 & 45 & 1 & 0.5144 & Sp 0.5219 & \textbf{$-$1.43} & 0.5047 & Sp 0.5118 & \textbf{$-$1.40} & 0.4909 & Sp 0.4989 & \textbf{$-$1.60} \\
poly3b & 45 & 45 & 1 & 0.5328 & Sp 0.5350 & \textbf{$-$0.40} & 0.5195 & PS 0.5210 & \textbf{$-$0.28} & 0.5090 & PS 0.5127 & \textbf{$-$0.73} \\
poly4a & 15 & 60 & 1 & 0.6855 & Sp 0.7043 & \textbf{$-$2.66} & 0.6702 & PS 0.6880 & \textbf{$-$2.60} & 0.6496 & PS 0.6651 & \textbf{$-$2.32} \\
poly4b & 60 & 60 & 1 & 0.6874 & PS 0.6880 & \textbf{$-$0.09} & 0.6648 & Sp 0.6718 & \textbf{$-$1.05} & 0.6502 & PS 0.6472 & +0.46 \\
poly5a & 15 & 75 & 1 & 0.8613 & Sp 0.8742 & \textbf{$-$1.48} & 0.8409 & PS 0.8439 & \textbf{$-$0.35} & 0.8184 & PS 0.8239 & \textbf{$-$0.67} \\
poly5b & 75 & 75 & 1 & 0.8106 & PS 0.8191 & \textbf{$-$1.03} & 0.7939 & PS 0.7991 & \textbf{$-$0.65} & 0.7718 & Sp 0.7764 & \textbf{$-$0.59} \\
\bottomrule
\end{tabular}
}
\caption{The 12 held-out instances.}
\label{tab:perheldout}
\end{table}

\end{document}